\documentclass[conference]{IEEEtran}
\IEEEoverridecommandlockouts
\usepackage{cite}
\usepackage{amsmath,amssymb,amsfonts}
\usepackage{algorithmic}
\usepackage{graphicx}
\usepackage{textcomp}
\usepackage{xcolor}
\usepackage{soul}
\usepackage{url}
\usepackage{comment}
\usepackage{siunitx}
\usepackage[font=small]{caption}
\usepackage{subfiles}
\usepackage{booktabs}
\usepackage{booktabs}
\usepackage{multirow}
\usepackage{enumitem}
\usepackage{algorithm}
\usepackage{algorithmic}

\usepackage[absolute,overlay]{textpos}
\usepackage{tabularx}
    \newcolumntype{L}{>{\raggedright\arraybackslash}X}
\usepackage{tikz}
\usetikzlibrary{arrows.meta,positioning,fit,shapes.multipart}
\usepackage{subcaption}
\def\BibTeX{{\rm B\kern-.05em{\sc i\kern-.025em b}\kern-.08em
    T\kern-.1667em\lower.7ex\hbox{E}\kern-.125emX}}
\begin{document}

\begin{textblock}{20}(1,0.5)
    \noindent J. Wu, M. H. Islam, H. Guerboukha, and S. Nie,
    ``Countering Scattering Using Near-Field Structured Beams at Sub-Terahertz Frequencies,'' in
    \textit{Asilomar Conference on Signals, Systems, and Computers},
    Pacific Grove, CA, USA, Oct. 25--28, 2026.
\end{textblock}
\title{Countering Scattering Using Near-Field Structured Beams at Sub-Terahertz Frequencies}

\author{\IEEEauthorblockN{\textbf{Junjie Wu}\IEEEauthorrefmark{1},
\textbf{Md Hasibul Islam}\IEEEauthorrefmark{2}, 
\textbf{Hichem Guerboukha}\IEEEauthorrefmark{2}, and
\textbf{Shuai Nie}\IEEEauthorrefmark{1}} 
\IEEEauthorblockA{\IEEEauthorrefmark{1}School of Electrical and Computer Engineering,
University of Georgia, Athens, GA 30602 USA}
\IEEEauthorblockA{\IEEEauthorrefmark{2}School of Science and Engineering, University of Missouri-Kansas City, Kansas City, MO 64110 USA}
\IEEEauthorblockA{Email: \url{junjie.wu@uga.edu}}}

\maketitle

\begin{abstract}
Diffuse scattering in sub-terahertz (THz) near-field channels spreads energy beyond finite receiver apertures and distorts the scattered wavefront. In this work, we investigate adaptive refocusing using a phase-only transmissive aperture controlled via received-power feedback. A two-dimensional analytical model of the complex scattered field is derived based on the Kirchhoff approximation and is compared with COMSOL full-wave simulations. The designed aperture phase is represented by Gaussian basis functions with their coefficients optimized via Bayesian optimization. Our numerical results show that at 300 GHz, a 0.1-m aperture with 15 phase coefficients increases peak electric-field magnitude by 3.4 dB for medium-rough surfaces and 2.7 dB for rough surfaces, and nearly doubles the focusing efficiency under strong distortion. Parametric sweeps further show the effects of aperture placement and link distance, along with a tradeoff between aperture size and phase dimension under a fixed optimization budget. These results demonstrate energy refocusing via limited feedback and identify design parameters for adaptive correction of rough-surface scattering.

\end{abstract}

\begin{IEEEkeywords}
Sub-terahertz frequency, near field, diffuse scattering, wavefront shaping, Bayesian optimization.
\end{IEEEkeywords}

\section{Introduction}
\label{sec:intro}
The growing demand for terabit-per-second data rates and ultra-low latency has driven increasing interest in the sub-terahertz (THz) spectrum in 100--300 GHz~\cite{akyildiz2022terahertz, jornet2025evolution}. Large apertures are often used at these frequencies to provide sufficient antenna gain to compensate for high path loss. However, 
the combination of high frequencies and large apertures inevitably extends the radiative near-field region, placing many practical communication links within this region. For example, at 300 GHz, a 10-cm aperture introduces a Fraunhofer distance of approximately 20 m. Within this near-field range, wavefront curvature can no longer be neglected, which complicates wave propagation modeling~\cite{liu2023near}. 

In sub-THz near-field channels, surface irregularities comparable to the wavelength further distort reflected wavefronts and redistribute power across different directions.
Meanwhile, the spatially varying amplitude and phase of the incident beam further complicate the scattered field. 
Although diffuse scattering components can support alternative non-line-of-sight (NLoS) paths~\cite{ma2019terahertz}, the received signal over such links may remain weak, particularly under strong scattering, as angular spreading directs part of the scattered power away from the finite receiver (Rx) aperture and wavefront distortion limits constructive interference at the Rx. This motivates adaptive wavefront control, which offers an opportunity to improve reception over rough-surface scattering. 

Previous studies have characterized rough-surface scattering via measurements and modeling~\cite{grossman2017submillimeter,cui2020evaluating}, incorporated its effects into THz channel models~\cite{khamse2023scattering,azpilicueta2023diffuse}, and investigated its impact on wireless links and network performance~\cite{ma2019terahertz,shen2023scattering}. Measurements in \cite{ma2019terahertz} show an approximately 14-dB power loss in the specular direction at 300 GHz due to rough-surface scattering, suggesting that scattering-induced distortion can degrade communication link performance. Wavefront shaping has also been studied in optics to focus light through strongly scattering media using adaptive feedback, phase conjugation, and transmission-matrix methods~
\cite{ding2024wavefront}. 
More recently, RF wavefront engineering has primarily been used to design focused beams and other structured beams based on known or estimated propagation geometry~\cite{singh2023wavefront,wu2026terahertz}. Building on these directions, we study adaptive wavefront correction of rough-surface scattering using a phase-only transmissive aperture (TA) controlled by scalar received-power feedback. Our main contributions include:
\begin{itemize}[leftmargin=1em]
    \item \textbf{Near-field scattering model:} We develop an analytical model based on the Kirchhoff approximation to describe the complex field scattered from rough surfaces under Gaussian-beam illumination in the near field  and compare it with full-wave simulations.
    \item \textbf{Adaptive wavefront correction:} We represent the phase profile of the TA using Gaussian basis functions and optimize their coefficients through Bayesian optimization to reduce the search dimension and enable correction using only received-power feedback.
    \item \textbf{Numerical design study:} We numerically evaluate refocusing at 300~GHz and examine the effects of TA placement, receiver distance, aperture size, and basis dimension.
\end{itemize}

\section{Near-field Scattering Model}
\label{sec:system}

\subsection{Scattered Field Formulation}
\label{sec:field_3D}
Suppose a rough surface $S$ is modeled as a perfect electric conductor (PEC) in free space, illuminated by incident electric and magnetic fields $\mathbf E_i$ and $\mathbf H_i$. The interaction between the incident field and the rough surface induces an equivalent electric surface current $\mathbf J_s$, which acts as the radiation source of the scattered electric and magnetic fields $\mathbf E_s$ and $\mathbf H_s$. From the PEC boundary condition, $\mathbf J_s(\mathbf r_s)=\hat{\mathbf n}(\mathbf r_s)\times\left[\mathbf H_i(\mathbf r_s)+\mathbf H_s(\mathbf r_s)\right]$, where $\mathbf r_s\in S$ and $\hat{\mathbf n}(\mathbf r_s)$ is the local unit normal pointing outward. The unknown $\mathbf H_s$ on the surface is approximated by the Kirchhoff approximation (KA)~\cite{nieto2006scattering}, which treats the rough surface locally at each illuminated point as an infinite tangent plane, so that
\begin{equation}
    \hat{\mathbf n}(\mathbf r_s)\times\mathbf H_s(\mathbf r_s)
    \approx
    \hat{\mathbf n}(\mathbf r_s)\times\mathbf H_r(\mathbf r_s),
\end{equation}
where $\mathbf H_r$ is the magnetic field reflected by the local tangent plane. For a PEC plane, the tangential components of $\mathbf H_i$ and $\mathbf H_r$ are equal, yielding
\begin{equation}
    \mathbf J_{\mathrm{s}}(\mathbf r_s)
    \approx 2\hat{\mathbf n}(\mathbf r_s)\times\mathbf H_i(\mathbf r_s).
    \label{eq:H_and_J}
\end{equation}

Thus, $\mathbf E_s$ at an arbitrary point $\mathbf r$ is obtained by integrating the radiation from the surface current $\mathbf J_{\mathrm{s}}$ over $S$:
\begin{equation}
    \mathbf E_s(\mathbf r)
    =-j\omega\mu_0\int_S
    \overline{\overline{\mathbf G}}(\mathbf r,\mathbf r_s)
    \cdot\mathbf J_{\mathrm{s}}(\mathbf r_s)\,dS,
    \label{eq:scattered_field}
\end{equation}
where $\omega$ is the angular frequency and $\mu_0$ is the permeability of free space. $\overline{\overline{\mathbf G}}(\mathbf r,\mathbf r_s)=\left(\mathbf I+\frac{\nabla\nabla}{k^2}\right)g_{3D}(\mathbf r,\mathbf r_s)$ is the dyadic Green's function without any far-field approximation~\cite{martin1998electromagnetic}, with $g_{3D}(\mathbf r,\mathbf r_s)=\frac{e^{-jkR}}{4\pi R}$ denoting the 3D free-space scalar Green's function, $R=|\mathbf r-\mathbf r_s|$, and $k=\omega\sqrt{\mu_0\epsilon_0}$. Here, $\mathbf I$ is the identity dyadic, $\epsilon_0$ is the permittivity of free space, and $\nabla$ acts on the observation coordinates. 

\subsection{Two-Dimensional Gaussian-Beam Scattering}
\begin{figure}[t]
    \centering   \includegraphics[width=0.8\columnwidth]{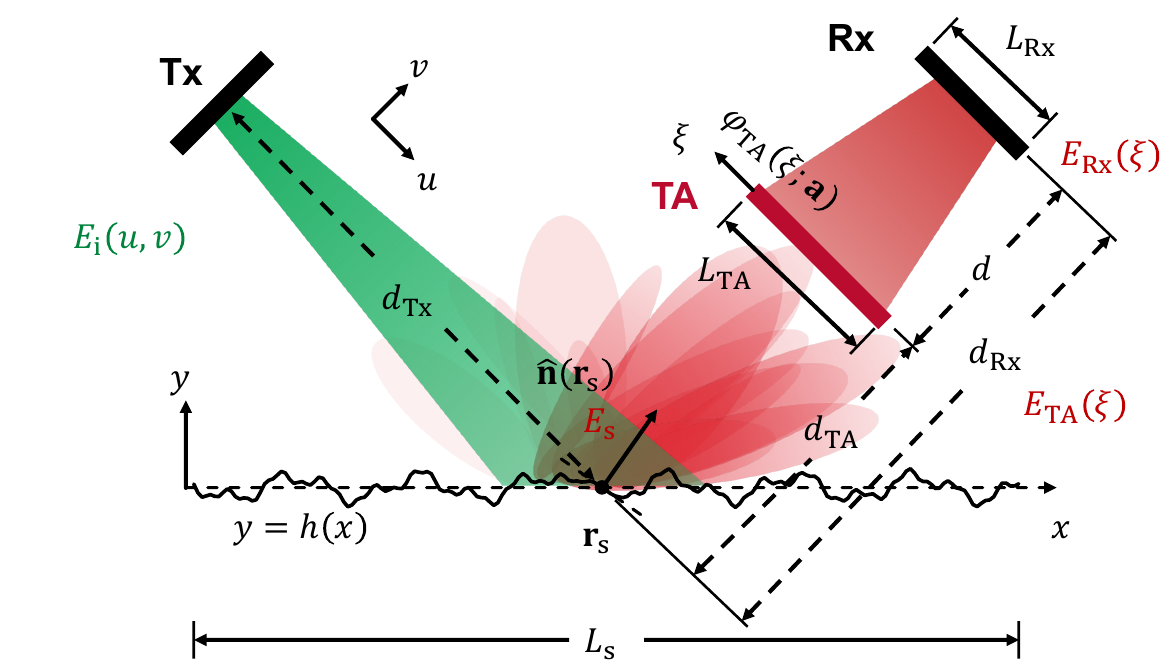}
    \caption{The Tx illuminates the rough surface with a Gaussian beam, and part of the scattered field reaches the TA, which reshapes the wavefront to focus it onto the Rx.}
    \label{fig:2D_geometry}
    \vspace{-3mm}
\end{figure}

We consider a 2D scattering model in the $xy$ plane, with the rough-surface geometry invariant along $z$. The mean surface lies along the $x$-axis with length $L_s$, and the roughness profile is described by $y=h(x)$. At each surface point $\mathbf r_s=(x,h(x))$, the local unit normal is
\begin{equation}
    \hat{\mathbf n}(\mathbf r_s)
    =\frac{-h'(x)\hat{\mathbf x}+\hat{\mathbf y}}
    {\sqrt{1+[h'(x)]^2}},
    \label{eq:local_unit_normal}
\end{equation}
where $h'(x)$ is the local surface slope. This surface is illuminated by a $z$-polarized Gaussian beam from the transmitter (Tx), located at a distance $d_{\mathrm{Tx}}$ from the center of the mean surface along the incident beam axis, as shown in Fig. \ref{fig:2D_geometry}. 

The incident field, described in local coordinates $u$ and $v$ along and perpendicular to the beam axis, is given by~\cite{stamnes2001transmission}
\begin{equation}
    \mathbf E_i(u,v)=\hat{\mathbf z}E_0\sqrt{\frac{w_0}{w(u)}}
    \exp\left[-\frac{v^2}{w^2(u)}\right]
    \exp[-j\Phi(u,v)],
    \label{eq:gassian_E_field}
\end{equation}
where $\Phi(u,v)=ku+\frac{kv^2}{2R_b(u)}-\frac{1}{2}\arctan \left(\frac{u}{z_R}\right)$ is the beam phase, and $E_0$ and $w_0$ are the electric field amplitude and beam radius at the waist, respectively. The Rayleigh distance, beam radius, and radius of curvature are given by $z_R=\frac{kw_0^2}{2}$, $w(u)=w_0\sqrt{1+\left(\frac{u}{z_R}\right)^2}$, and $R_b(u)=u+\frac{z_R^2}{u}$, respectively. At each surface point $\mathbf r_s$, $\mathbf E_i$ is evaluated by expressing $(u,v)$ in terms of global coordinates $(x,y)$. Applying the derivation in Sec.~\ref{sec:field_3D} to the 2D case yields
\begin{equation}
    \mathbf E_s(\mathbf r)
    =2\int_{\mathcal{L}_s}
    \overline{\overline{\mathbf G}}(\mathbf r,\mathbf r_s)
    \cdot\left[
    \hat{\mathbf n}(\mathbf r_s)\times
    \left(\nabla\times\mathbf E_i(\mathbf r_s)\right)
    \right]d\ell,
\end{equation}
where $\mathcal{L}_s$ denotes the rough surface profile and $d\ell=\sqrt{1+[h'(x)]^2}\,dx$ is the differential length. Here, $g_{3D}$ in $\overline{\overline{\mathbf G}}$ is replaced by $g_{2D}=-\frac{j}{4}H_0^{(2)}(k|\mathbf r-\mathbf r_s|)$, where $H_0^{(2)}$ is the zeroth-order Hankel function of the second kind~\cite{martin1998electromagnetic}.

\subsection{Scattered-Field Model Validation}
\begin{figure*}[t]
    \centering
    \begin{subfigure}[t]{0.32\textwidth}
        \centering
        \includegraphics[width=\linewidth]{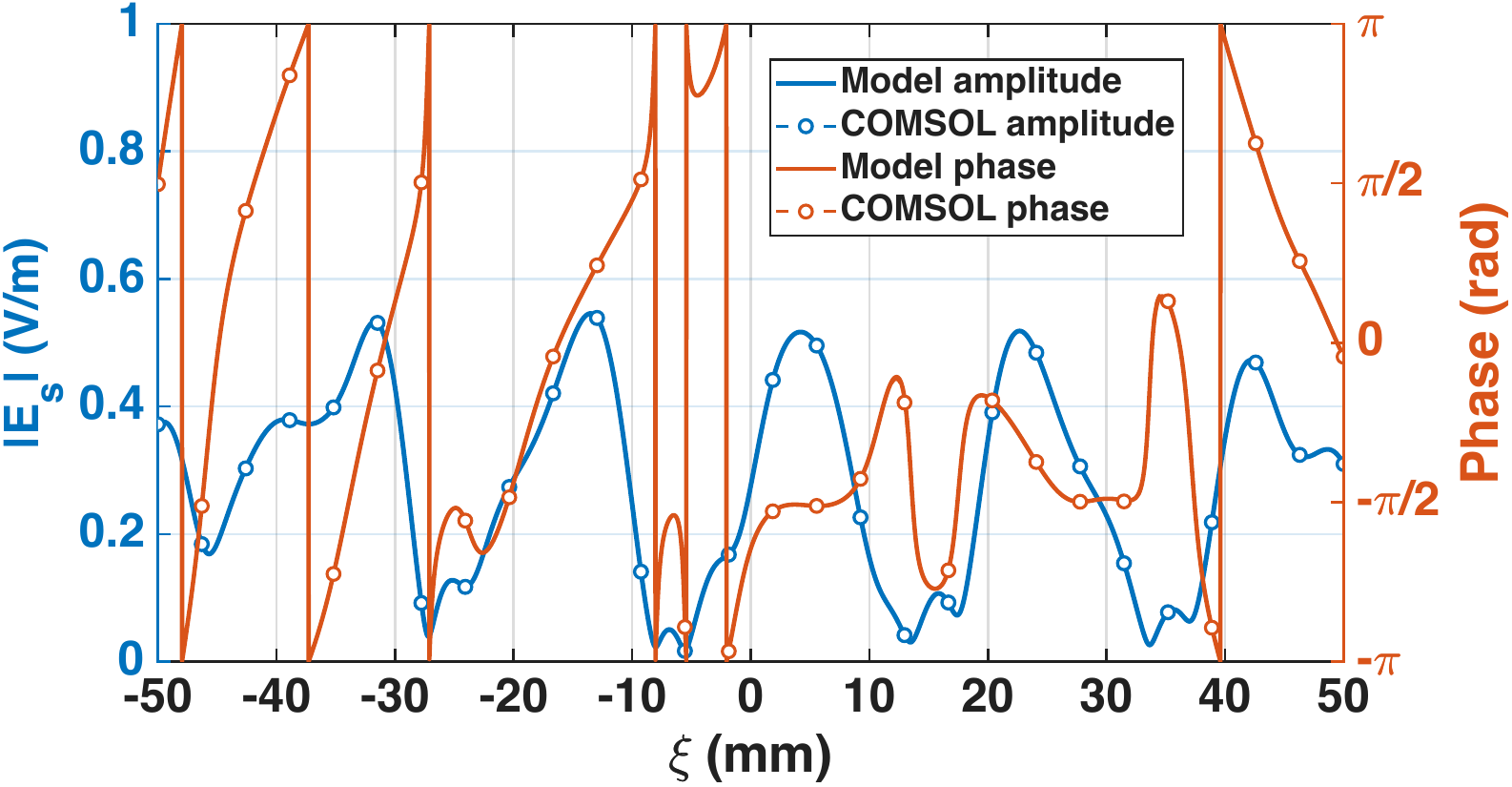}
        \caption{$L_c=40$ mm}
        \label{fig:scattering_Lc40}
    \end{subfigure}
    \hfill
    \begin{subfigure}[t]{0.32\textwidth}
        \centering
        \includegraphics[width=\linewidth]{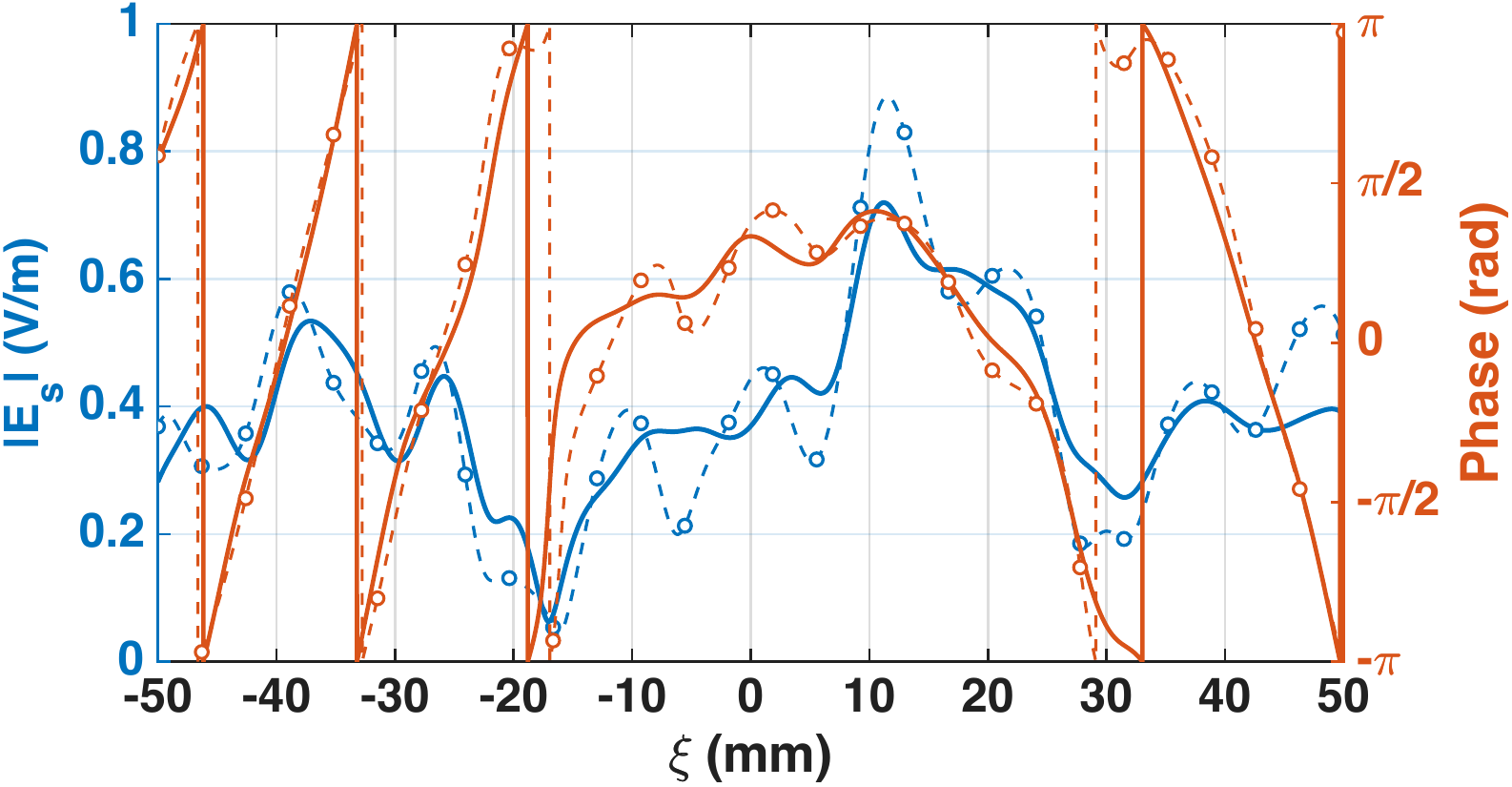}
        \caption{$L_c=20$ mm}
        \label{fig:scattering_Lc20}
    \end{subfigure}
    \hfill
    \begin{subfigure}[t]{0.32\textwidth}
        \centering
        \includegraphics[width=\linewidth]{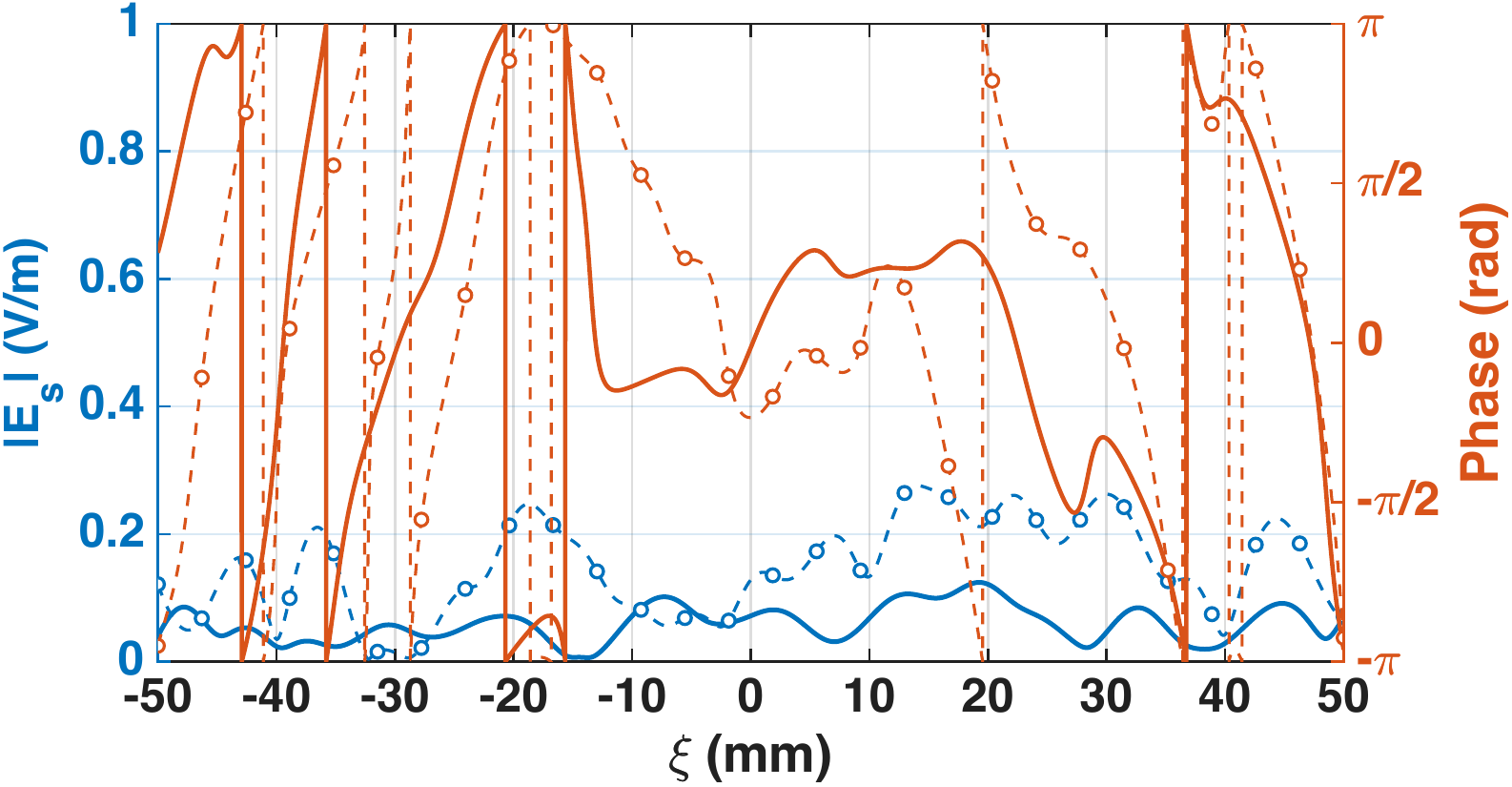}
        \caption{$L_c=1$ mm}
        \label{fig:scattering_Lc1}
    \end{subfigure}
    \caption{Comparison of the scattered electric field $\mathbf{E}_s$ along the observation plane with coordinate $\xi$ between the analytical model (solid curves) and COMSOL full-wave simulations (dashed curves) at 300 GHz, with different $L_c$ and the same $h_{\mathrm{rms}}=3$ mm. Blue and orange curves represent the field amplitude and phase, respectively.}
    \label{fig:scattering_validation}
     \vspace{-3mm}
\end{figure*}
For validation, the derived scattering model is compared with COMSOL Multiphysics simulations using identical rough-surface profiles. Surface roughness is characterized by the root-mean-square (RMS) height $h_{\mathrm{rms}}$ and correlation length $L_c$, which describe the magnitude of surface height variations and how rapidly they vary, respectively. The model is evaluated at both 100 and 300 GHz under various roughness conditions, and the observation plane is located 1 m from the mean surface within the near-field region. Fig. \ref{fig:scattering_validation} presents three representative cases at $f=300$ GHz with $h_{\mathrm{rms}}=3$ mm and $L_c= \{40, 20, 1\}$ mm. According to the Rayleigh roughness criterion, a surface is considered electrically rough when $h_{\mathrm{rms}}>\frac{\lambda}{8\cos\theta_i}$ \cite{ogilvy1991theory}. At an incident angle of $\theta_i=45^\circ$, the threshold is approximately $0.18$ mm, indicating that all three cases are electrically rough.

For $L_c=40$ and $20$ mm, the analytical model agrees well with the COMSOL simulations in both amplitude and phase, despite the surfaces being electrically rough. When $L_c$ decreases to $1$ mm, comparable to the wavelength at 300 GHz, the discrepancies become more noticeable. 
Such discrepancies arise because rapid surface variations make the local tangent-plane approximation invalid. Overall, these results show that the derived model can characterize the position-dependent phase and amplitude of the scattered field in the near field, providing a computationally efficient alternative to full-wave simulations for evaluating adaptive wavefront correction.

\section{Adaptive Wavefront Correction Using Received-Power Feedback}
\subsection{Transmissive Aperture and Received-Field Model}
\label{sec:TAdesign}
To correct the distorted wavefront, a phase-only transmissive aperture (TA) with length $L_{\mathrm{TA}}$ is designed and placed between the rough surface and the Rx, with both centered along the specular direction at distances $d_{\mathrm{TA}}$ and $d_{\mathrm{Rx}}$ from the mean-surface center, respectively, as shown in Fig. \ref{fig:2D_geometry}. The finite TA applies spatially varying phase shifts, controlling the portion of the scattered field passing through it. Let $E_{s,z}(\xi)$ denote the $z$ component of the scattered field $\mathbf E_s$ along the TA plane, including beyond the TA, 
where $\xi$ is the transverse coordinate with $\xi=0$ at the center of the TA. Thus, the electric field immediately after the TA plane is expressed as 
\begin{equation}
    E_{\mathrm{TA}}(\xi)=
    \begin{cases}
    E_{s,z}(\xi)e^{j\phi_{\mathrm{TA}}(\xi)},
    & |\xi|\leq L_{\mathrm{TA}}/2,\\
    E_{s,z}(\xi),
    & |\xi|>L_{\mathrm{TA}}/2,
    \end{cases}
\end{equation}
where $\phi_{\mathrm{TA}}(\xi)$ is the configured phase profile. 

The field then continues propagating to the Rx with aperture length $L_{\mathrm{Rx}}$, which is assumed to be parallel to the TA and separated by a distance $d$. Using the angular spectrum method, the received field is
\begin{equation}
    E_{\mathrm{Rx}}(\xi)
    =\mathcal F^{-1}\left\{
    H(k_\xi,d)\mathcal F\left\{E_{\mathrm{TA}}(\xi)\right\}
    \right\},
\end{equation}
where $\mathcal F$ and $\mathcal F^{-1}$ denote the Fourier and inverse Fourier transforms, respectively. The transfer function is $H(k_\xi,d)=\exp\left(-jd\sqrt{k^2-k_\xi^2}\right)$, where $k_\xi$ is the transverse spatial wavenumber. The power captured by the finite-dimension Rx aperture can be approximated as
\begin{equation}
    P_r \approx \frac{1}{2\eta_0}
    \int_{-L_{\mathrm{Rx}}/2}^{L_{\mathrm{Rx}}/2}
    |E_{\mathrm{Rx}}(\xi)|^2\,d\xi,
    \label{eq:Pr}
\end{equation}
where $\eta_0$ is the free-space wave impedance. An appropriate TA phase profile allows the fields to combine constructively at the Rx and thus increases the received power.

\subsection{Distorted Wavefront Correction}
\label{sec:correction}
Although the forward model in Sec.~\ref{sec:system} predicts the scattered field incident on the TA for a given rough-surface geometry, the exact surface roughness profile is generally unknown in practice. 
Directly measuring the complex field at each TA element is also impractical, as it would require additional hardware, increasing system cost and complexity. Consequently, direct design of the TA phase profile is challenging. Instead, the system can configure the TA phase profile and measure the received power at the Rx. Since the relationship between the applied phase profile and received power is unknown to the transceiver, phase correction becomes a black-box optimization problem. Bayesian optimization (BO)~\cite{frazier2018tutorial} is thus used to maximize the received power using only power measurements.

\subsubsection{Reduced-Dimension Phase Control}
At 300 GHz, a 0.1-m TA with $\lambda/2$ element spacing may have approximately 200 phase elements, so optimizing each element independently leads to a high-dimensional search space, making BO inefficient. Thus, the phase profile is instead expressed as a linear combination of $M$ basis functions:
\begin{equation}
    \phi_{\mathrm{TA}}(\xi;\mathbf a)
    =\sum_{m=1}^{M}a_m\psi_m(\xi),
\end{equation}
where $\psi_m(\xi)$ is the $m$th basis function and $\mathbf a=[a_1,\ldots,a_M]^T$ is the weight vector. This representation reduces the optimization dimension from the number of phase elements to $M$.

In optics, basis functions such as Zernike polynomials and Fourier modes are commonly used for wavefront representation~\cite{dai2006wavefront}.
Here, we use Gaussian basis functions~\cite{gaussian} to represent the arbitrary phase profile, due to their precision in capturing local phase variation with the lowest representation error among the basis functions considered, which is expressed as
\begin{equation}
    \psi_m(\xi)=\exp\left[-\left(\frac{\xi-c_m}{w_g}\right)^2\right],
\end{equation}
where $c_m$ denotes the center of the $m$-th Gaussian basis function, and $w_g$ controls the spatial width, both affecting the phase representation. Following~\cite{gaussian}, the centers are uniformly spaced across the TA with spacing $S=L_{\mathrm{TA}}/(M-1)$, and the width is defined as $w_g=2S$.

\subsubsection{Received-Power-Only Bayesian Optimization}
With the reduced-dimensional phase representation, the received-power maximization problem is formulated as
\begin{equation}
    \mathbf a^*=\arg\max_{\mathbf a\in\mathcal A}P_r(\mathbf a),
    \label{eq:bo_objective}
\end{equation}
where $\mathcal A\subset\mathbb R^M$ represents the $M$-dimensional search space of the basis coefficients, and $\mathbf a^*$ is obtained using BO with a relatively small number of received-power measurements. A Gaussian process (GP) regression model is used to guide BO by learning the relationship between the basis coefficients and received power, with $P_r(\cdot)\sim\mathcal{GP}\left(\mu(\cdot),\kappa(\cdot,\cdot)\right)$,
where $\mu$ is the mean function and $\kappa$ is the covariance function, or kernel, describing the similarity between the received power associated with coefficient vectors $\mathbf a$ and $\mathbf a'$. The GP model is initially trained using $N_{init}$ data points and subsequently updated as the training dataset $\mathcal D_n=\{(\mathbf a_i,P_r(\mathbf a_i))\}_{i=1}^n$ expands, gradually refining its predictions of received power for unevaluated coefficient vectors.

The expected improvement (EI) acquisition function is used to select the next coefficient vector $\mathbf a$ for evaluation by maximizing the potential improvement in received power:
\begin{equation}
    \mathbf a_{n+1}
    =\arg\max_{\mathbf a\in\mathcal A}
    \mathbb E_n\left[
    \max\left(P_r(\mathbf a)-P_{r,n}^*,0\right)
    \right],
\end{equation}
where $P_{r,n}^*=\max_{1\leq i\leq n}P_r(\mathbf a_i)$ is the highest received power in the dataset, and $\mathbb E_n[\cdot]$ denotes the expectation under the GP model given $\mathcal D_n$. After $N_{\max}$ evaluations, the optimal coefficient vector $\mathbf a^*$ is obtained, and the corresponding TA phase profile is given by $\phi_{\mathrm{TA}}(\xi;\mathbf a^*)$, as summarized in Algorithm~\ref{alg:bo}.

\begin{algorithm}[ht]
\caption{Received-Power-Only Bayesian Optimization}
\label{alg:bo}
\begin{algorithmic}[1]
\REQUIRE Search space $\mathcal A$, $N_{\mathrm{init}}$, $N_{\max}$
\FOR{$i=1,\ldots,N_{\mathrm{init}}$}
    \STATE Select $\mathbf a_i\in\mathcal A$ and measure $P_r(\mathbf a_i)$
\ENDFOR
\STATE Initialize $\mathcal D_{N_{\mathrm{init}}}
=\{(\mathbf a_i,P_r(\mathbf a_i))\}_{i=1}^{N_{\mathrm{init}}}$
\FOR{$n=N_{\mathrm{init}},\ldots,N_{\max}-1$}
    \STATE Fit the GP using $\mathcal D_n$
    \STATE Select $\mathbf a_{n+1}$ by maximizing EI
    \STATE Apply $\phi_{\mathrm{TA}}(\xi;\mathbf a_{n+1})$ and measure $P_r(\mathbf a_{n+1})$
    \STATE $\mathcal D_{n+1}\gets\mathcal D_n
    \cup\{(\mathbf a_{n+1},P_r(\mathbf a_{n+1}))\}$
\ENDFOR
\STATE \textbf{Output:} Best measured coefficient vector $\mathbf a^*$
\end{algorithmic}
\end{algorithm}
\vspace{-3mm}
\begin{figure*}[t]
    \centering
    \begin{subfigure}[t]{0.23\textwidth}
        \centering
        \includegraphics[width=\linewidth,height=3cm]{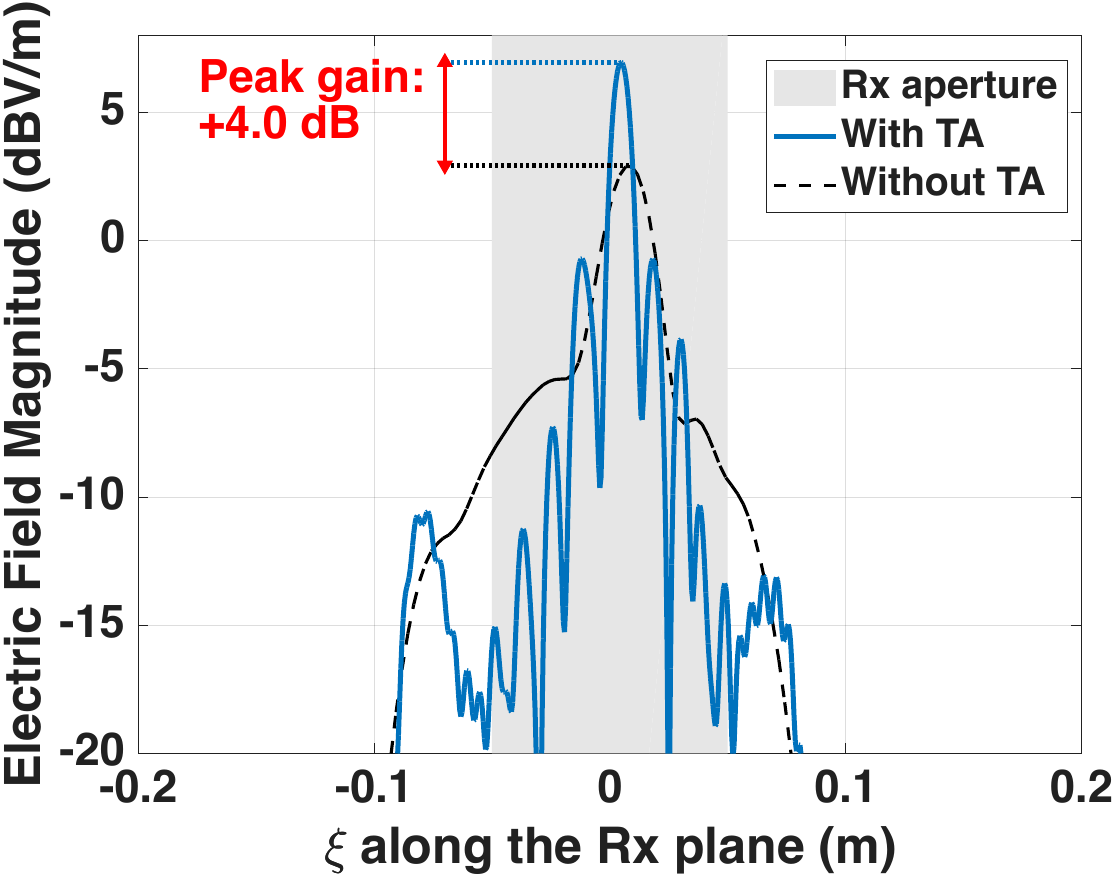}
        \caption{$h_{\mathrm{rms}}=0.1$ mm, $L_c=40$ mm}
        \label{fig:refocusing_smooth}
    \end{subfigure}
    \hfill
    \begin{subfigure}[t]{0.23\textwidth}
        \centering
        \includegraphics[width=\linewidth,height=3cm]{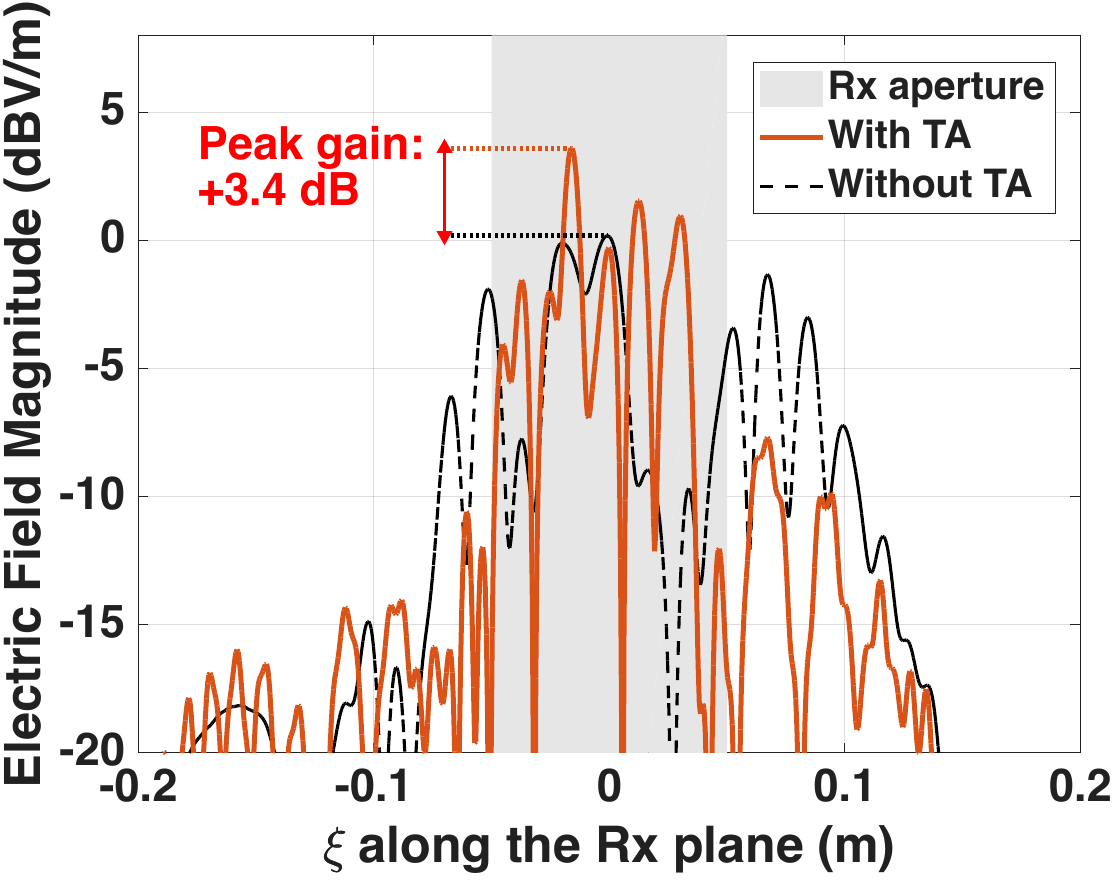}
        \caption{$h_{\mathrm{rms}}=0.5$ mm, $L_c=25$ mm}
        \label{fig:refocusing_medium}
    \end{subfigure}
    \hfill
    \begin{subfigure}[t]{0.23\textwidth}
        \centering
        \includegraphics[width=\linewidth,height=3cm]{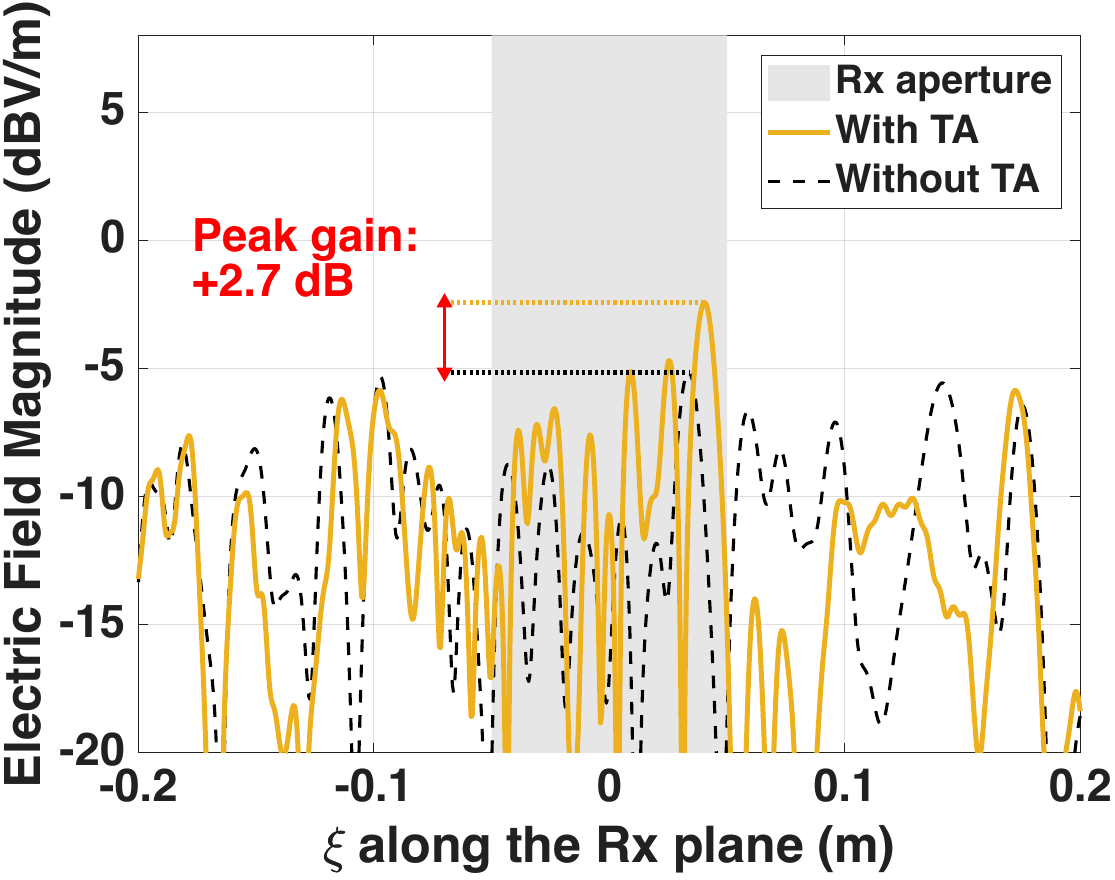}
        \caption{$h_{\mathrm{rms}}=1$ mm, $L_c=10$ mm}
        \label{fig:refocusing_rough}
    \end{subfigure}
    \hfill
    \begin{subfigure}[t]{0.23\textwidth}
        \centering
        \includegraphics[width=\linewidth,height=3cm]{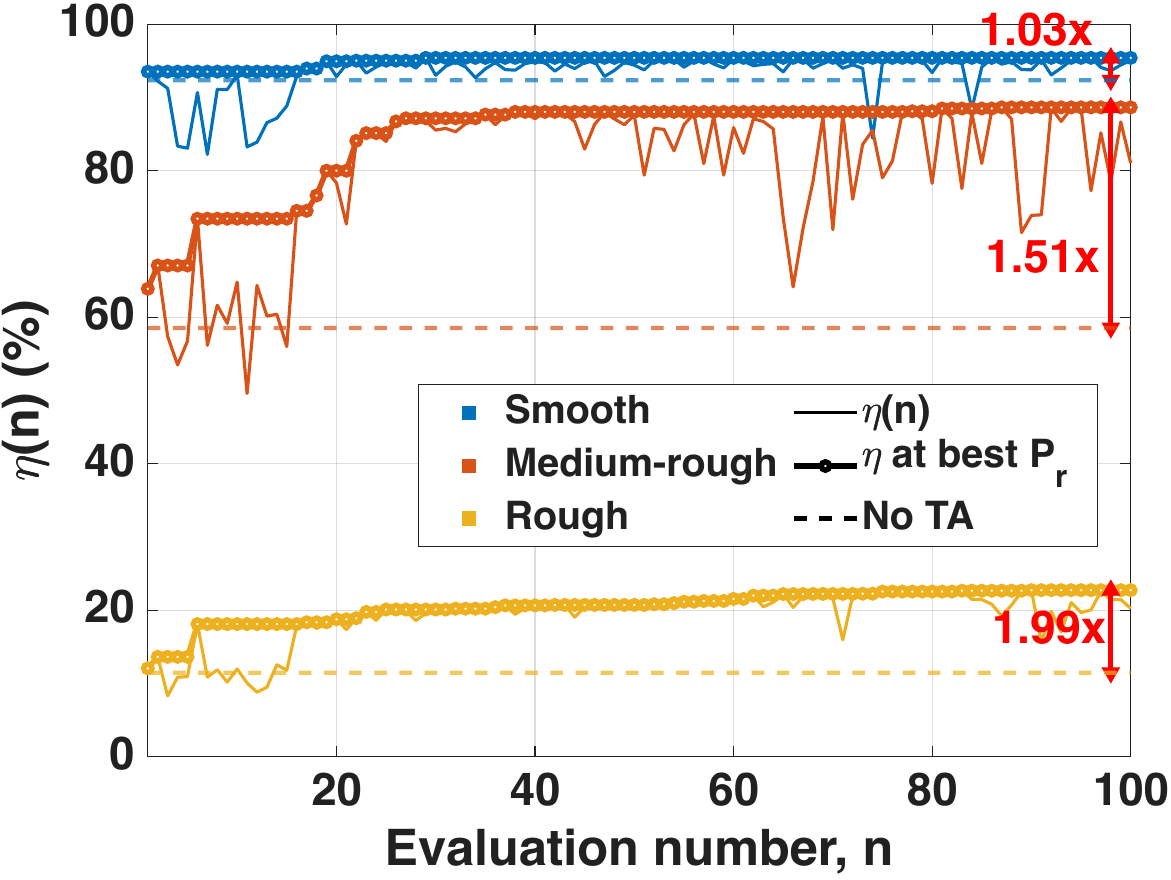}
        \caption{BO}
        \label{fig:refocusing_bo}
    \end{subfigure}
    \caption{(a)--(c) compare the electric-field magnitude distributions with TA correction (solid curves) and without TA correction (dashed curves) for smooth, medium-rough, and rough surfaces, respectively, and (d) shows the corresponding focusing efficiency during BO evaluations.}
    \label{fig:refocusing_performance}
    \vspace{-6mm}
\end{figure*}

\section{Numerical Results}
To evaluate refocusing performance under different system configurations, received-power feedback is computed numerically using Eq.~\eqref{eq:Pr}. The parameters are listed in Table~\ref{tab:parameters}. We consider three roughness levels, with $(h_{\mathrm{rms}},L_c)=(0.1,40)$, $(0.5,25)$, and $(1,10)$ mm, representing smooth, medium-rough, and rough surfaces, respectively. According to the Rayleigh criterion, both the medium-rough and rough surfaces are electrically rough. 


\subsection{Refocusing Performance}
After phase correction, the scattered field becomes more concentrated within the Rx aperture, and its peak field magnitude, expressed in dBV/m as $20\log_{10}|E_{\mathrm{Rx}}|$, increases by 4 dB for the smooth surface, 3.4 dB for the medium-rough, and 2.7 dB for the rough case, as shown in Fig.~\ref{fig:refocusing_smooth}--\ref{fig:refocusing_rough}. The refocusing performance of the TA is further evaluated using the focusing efficiency, defined as
\begin{equation}
    \eta=
    \frac{\int_{-L_{\mathrm{Rx}}/2}^{L_{\mathrm{Rx}}/2}
    |E_{\mathrm{Rx}}(\xi)|^2\,d\xi}
    {\int_{-\infty}^{\infty}
    |E_{\mathrm{Rx}}(\xi)|^2\,d\xi},
    \label{eq:focusing_efficiency}
\end{equation}
where the numerator and denominator represent the power captured by the finite Rx aperture and the total scattered power crossing the infinite Rx plane, respectively. Compared with the no-TA case, a higher $\eta$ indicates that TA corrects the distorted wavefronts, concentrating more scattered power within the Rx. Fig.~\ref{fig:refocusing_bo} shows that the focusing efficiency generally improves during BO, with fluctuations due to the balance between exploration and exploitation. As roughness increases, the final relative improvement due to correction becomes larger. For the roughest surface, the TA nearly doubles the efficiency from about 10\% to 20\%, but the efficiency remains much lower than for weaker scattering cases, showing that TA phase correction can significantly reshape the distorted wavefront but cannot fully overcome severe distortion.

\begin{table}[t]
\caption{Parameters of Numerical Study}
\label{tab:parameters}
\centering
\footnotesize
\setlength{\tabcolsep}{2pt}
\scalebox{0.9}{
\renewcommand{\arraystretch}{1.0}
\begin{tabular}{@{}ll|ll|ll|ll@{}}
\toprule
Param. & Value & Param. & Value & Param. & Value & Param. & Value \\
\midrule
$d_{\mathrm{Tx}}$ & 1 m & $d_{\mathrm{TA}}$ & 0.4 m & $d_{\mathrm{Rx}}$ & 1 m & $d$ & 0.6 m \\
$f$ & 300 GHz & $\theta_i$ & $45^\circ$ & $w_0$ & 0.05 m & $N_{\mathrm{init}}$ & 15 \\
$L_s$ & 0.3 m & $L_{\mathrm{TA}}$ & 0.1 m & $L_{\mathrm{Rx}}$ & 0.1 m & $N_{\max}$ & 100 \\
$M$ & 15 & GP kernel & Mat\'ern 3/2 & & & & \\
\bottomrule
\vspace{-6mm}
\end{tabular}}
\end{table} 

\subsection{Impact of System Configuration}
To study the impact of system configuration, such as TA and Rx locations and aperture sizes, on refocusing performance, we consider 10 surface realizations for each roughness level and use the parameters in Table~\ref{tab:parameters} unless otherwise specified.

\subsubsection{TA and Rx Locations}
\begin{figure}[th]
    \centering
    \begin{subfigure}[t]{0.48\columnwidth}
        \centering      \includegraphics[width=\linewidth]{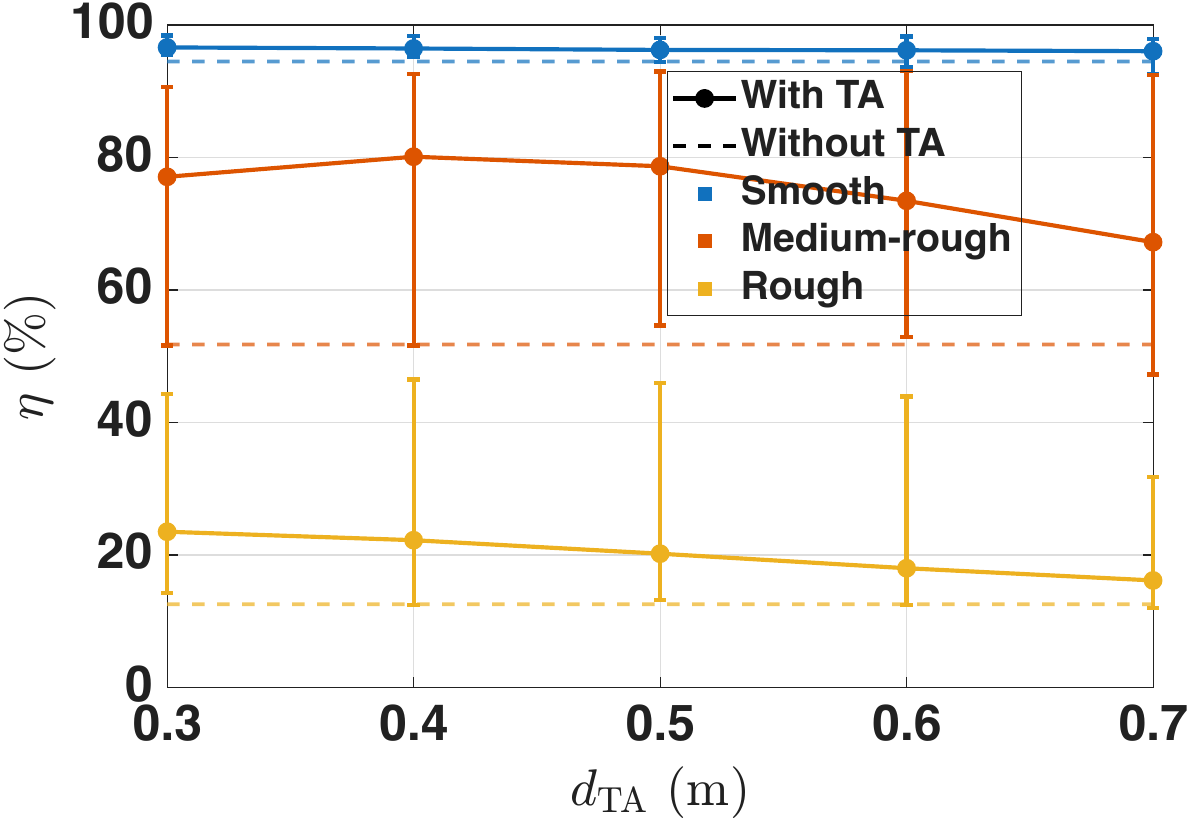}
        \caption{TA placement}
        \label{fig:TA_placement}
    \end{subfigure}
    \hfill
    \begin{subfigure}[t]{0.48\columnwidth}
        \centering     \includegraphics[width=\linewidth]{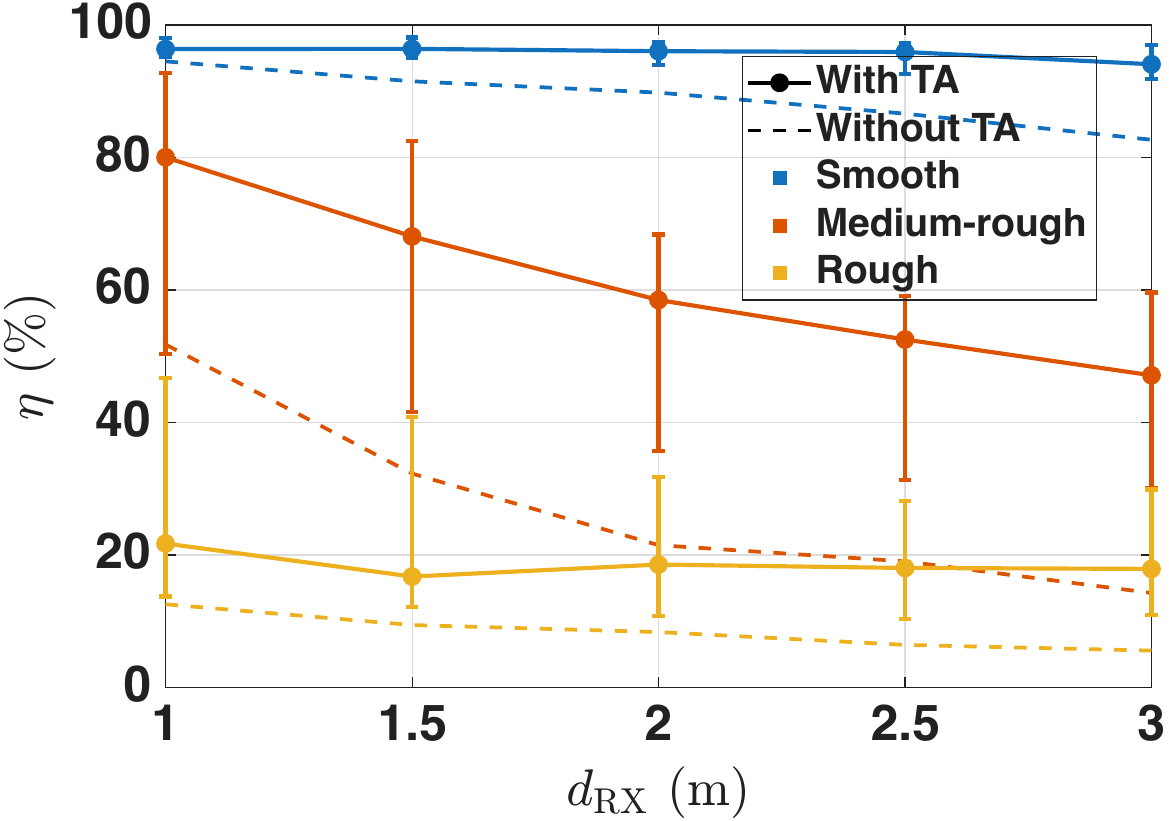}
        \caption{Link distance}
        \label{fig:Rx_placement}
    \end{subfigure}
    \caption{Impact of (a) TA placement and (b) link distance on the focusing efficiency for three roughness levels. Curves represent the mean efficiency over 10 rough-surface realizations, with error bars showing the minimum and maximum values.}
    \label{fig:TA_Rx_locations}
     \vspace{-3mm}
\end{figure}
The distance between the TA and rough surface, $d_{\mathrm{TA}}$, is varied from 0.3 to 0.7 m to study the impact of TA placement. As shown in Fig.~\ref{fig:TA_placement}, the focusing efficiency is nearly independent of TA location for the smooth surface, as the scattered field is already collimated, but becomes more sensitive to placement as roughness increases. For the medium-rough surface, the mean efficiency changes little between $d_{\mathrm{TA}}=0.3$ and $0.4$ m, whereas for the rough surface, it initially decreases as the TA moves farther away. This is because stronger scattering spreads the field more widely, so a smaller portion of the field is available for correction as the TA moves farther from the scattering surface. With $d_{\mathrm{TA}}=0.4$ m, increasing $d_{\mathrm{Rx}}$ from $1$ to $3$ m reduces the focusing efficiency, as shown in Fig.~\ref{fig:Rx_placement}. However, as Rx moves farther away, the focusing efficiency decreases more slowly with TA correction than without TA. For longer links, the TA reshapes the wavefront before it reaches the Rx, limiting further spreading of the scattered field and concentrating more of the field within the finite Rx aperture. 

\subsubsection{TA Size and Basis Dimension}
The impact of TA aperture size is evaluated by varying $L_{\mathrm{TA}}$ from $0.025$ to $0.3$ m while keeping $d_{\mathrm{TA}}=0.4$ m. As shown in Table~\ref{tab:TA_size_basis}, the mean focusing efficiency $\bar{\eta}$ over 10 surface realizations initially increases with aperture size but begins to decrease beyond approximately $0.15$ m for the medium-rough and rough surfaces. Although a larger TA captures more of the distorted field for correction, the number of basis functions may be insufficient to represent phase variations across a larger aperture. To further investigate this, the basis dimension $M$ is varied for $L_{\mathrm{TA}}=0.15$ and $0.25$ m. For $L_{\mathrm{TA}}=0.25$ m, increasing $M$ generally improves the focusing efficiency by providing a finer spatial resolution for phase representation. In contrast, for $L_{\mathrm{TA}}=0.15$ m, using more than 15 basis functions does not consistently improve the efficiency, as $M=15$ already provides relatively fine spatial resolution, whereas a larger $M$ increases the optimization difficulty. Therefore, the TA size and basis dimension should be jointly considered.
\begin{table}[t]
\caption{Impact of TA Aperture Size and Basis Dimension on Mean Focusing Efficiency (\%) over 10 Rough-Surface Realizations}
\label{tab:TA_size_basis}
\centering
\footnotesize
\setlength{\tabcolsep}{3pt}
 \scalebox{0.93}{
\renewcommand{\arraystretch}{0.95}
\begin{tabular}{@{}clccc@{}}
\toprule
Varied Parameter & Value & Smooth & Medium-rough & Rough \\
\midrule
\multirow{7}{*}{\shortstack[c]{$L_{\mathrm{TA}}$ (m)\\($M=15$)}}
& 0.025 & 94.0 & 52.8 & 13.8 \\
& 0.05  & 94.3 & 65.1 & 15.4 \\
& 0.10  & 96.4 & 80.1 & 22.2 \\
& 0.15  & 99.4 & 81.4 & 23.2 \\
& 0.20  & 99.6 & 77.8 & 21.0 \\
& 0.25  & 99.6 & 72.7 & 18.6 \\
& 0.30  & 99.5 & 71.5 & 17.9 \\
\midrule
\multirow{5}{*}{\shortstack[c]{$M$\\($L_{\mathrm{TA}}=0.15$ m)}}
& 10 & 99.3 & 74.5 & 19.0 \\
& 15 & 99.4 & 81.4 & 23.2 \\
& 20 & 99.0 & 79.7 & 24.2 \\
& 25 & 98.7 & 79.0 & 23.5 \\
& 30 & 97.8 & 76.3 & 23.0 \\
\midrule
\multirow{5}{*}{\shortstack[c]{$M$\\($L_{\mathrm{TA}}=0.25$ m)}}
& 10 & 98.9 & 66.4 & 15.6 \\
& 15 & 99.6 & 72.7 & 18.6 \\
& 20 & 99.6 & 79.6 & 21.8 \\
& 25 & 99.3 & 81.7 & 23.8 \\
& 30 & 99.6 & 80.0 & 23.9 \\
\midrule
\multicolumn{1}{c}{No TA}
&-- & 94.5 & 51.8 & 12.6 \\
\bottomrule
\end{tabular}}
 \vspace{-4mm}
\end{table}
\vspace{-2mm}
\section{Conclusion}
\label{sec:conclusion}
In this work, a transmissive aperture (TA) with low-dimensional phase control is designed to counter scattering-induced wavefront distortion in sub-THz near-field channels using Bayesian optimization with received-power feedback. An analytical near-field scattering model is developed for efficient evaluation of wavefront correction. Numerical results show that the designed TA concentrates more scattered power within the Rx aperture. Refocusing performance depends on TA placement and link distance, while aperture size and basis dimension should be co-designed under practical optimization constraints. These results demonstrate that scalar power feedback can guide adaptive phase correction without prior knowledge of the rough surface and complex scattered field.



\section*{Acknowledgment}
This work is supported by the National Science Foundation grants 2339811, 2700944, 2402784 and the Air Force Office of Scientific Research (AFOSR) grant FA9550-26-1-B243.

\bibliography{refereces}
\bibliographystyle{ieeetr}

\end{document}